\documentclass[
aps,
reprint,
longbibliography,
superscriptaddress,
amsmath,
amssymb,
]{revtex4-2}

\usepackage{floatrow}
\usepackage{threeparttable}
\usepackage{booktabs}
\usepackage{setspace}
\usepackage{amsmath}
\usepackage{graphicx}
\usepackage{hyperref}
\usepackage[mathlines]{lineno}
\usepackage{textcomp}
\usepackage{gensymb}
\usepackage{url}
\usepackage[version=3]{mhchem}
\usepackage{multirow}
\usepackage[american]{babel}
\usepackage{textgreek}
\usepackage{amsfonts,amssymb}
\usepackage{miller}
\usepackage{xcolor}

\newif\ifappendixreview
\appendixreviewtrue

\newcommand{\appadded}[1]{{\leavevmode#1}}

\begin{document}

\title{Harmonic control of anharmonic thermal transport in cubic boron arsenide}

\author{Shouhang Li}
\email{shouhang.li@mrdi.org.hk}
\affiliation{The Hong Kong Microelectronics Research and Development Institute, Hong Kong, 999077, China}

\author{Junlei Zhao}
\email{junlei.zhao@mrdi.org.hk}
\affiliation{The Hong Kong Microelectronics Research and Development Institute, Hong Kong, 999077, China}

\date{\today}

\begin{abstract}
Heat removal constrains the sustained performance of advanced logic chips and high-power transistors~\cite{van2020co, kang2021integration}.
Cubic boron arsenide (c-BAs) has ultrahigh lattice thermal conductivity~\cite{lindsay2013first, li2018high, tian2018unusual, kang2018experimental}, with spatially resolved measurements reaching $\sim$1600~$\mathrm{W\,m^{-1}\,K^{-1}}$ at room temperature~\cite{xiang2026slow}. 
This value exceeds the $\sim$1200~$\mathrm{W\,m^{-1}\,K^{-1}}$ predicted for a defect-free crystal using a computationally intensive treatment of four-phonon scattering~\cite{zhou2023extreme, han2022fourphonon}.
This discrepancy is unexpected because defects in real crystals ordinarily reduce thermal conductivity by scattering phonons.
Here we show that the harmonic phonon spectrum controls the strength of anharmonic scattering in c-BAs even when the available scattering phase space changes little.
By accurately describing the harmonic dynamics, the \textit{ab initio} model more closely reproduces the measured optical phonon frequencies and predicts weaker scattering, and hence a higher room-temperature thermal conductivity of 1649~$\mathrm{W\,m^{-1}\,K^{-1}}$, providing a microscopic explanation for experimental values near its upper limits.
The frequency shifts alter phonon populations and reduce the inverse-frequency weights of allowed collisions.
A model with an overly soft harmonic spectrum can therefore reproduce the scattering restrictions that favour heat conduction while overestimating the strength of the collisions that limit it.
\end{abstract}

\maketitle

The performance and power density that advanced logic chips and high-power transistors can sustain depend on how efficiently heat is removed from their active regions~\cite{chowdhury2009onchip, yan2012graphene, van2020co, chen2025breaking, kim2025demonstration}.
The need to spread heat from localized hot spots has drawn attention to cubic boron arsenide (c-BAs), a semiconductor whose exceptionally high lattice thermal conductivity has already been exploited for device cooling~\cite{kang2018experimental, kang2021integration}.
A reliable estimate of the intrinsic thermal conductivity of c-BAs would provide a benchmark for judging how much further improvements in crystal quality could raise its measured value. Establishing that benchmark requires understanding how strongly phonons scatter even in a defect-free crystal.

The first prediction of exceptionally high thermal conductivity in c-BAs rested on two features of its phonon spectrum~\cite{lindsay2013first}.
A large frequency gap between the acoustic and optical branches restricts three-phonon processes involving two acoustic modes and one optical mode, while the close spacing of the acoustic branches limits scattering among three acoustic modes.
Using Raman and infrared spectroscopy, Lin \textit{et al.} showed that the acoustic--optical gap strongly suppresses three-phonon scattering of zone-centre optical phonons in isotopically enriched c-BAs over a wide temperature range~\cite{lin2026exceptional}.
For the heat-carrying acoustic phonons, the suppression of three-phonon scattering enhances the relative importance of four-phonon processes even at room temperature~\cite{feng2016quantum}.
Including these processes lowered the predicted room-temperature thermal conductivity from $\sim$2200 to $\sim$1400~$\mathrm{W\,m^{-1}\,K^{-1}}$~\cite{feng2017four}.
Extensive measurements on independently grown crystals confirmed the exceptionally high thermal conductivity of c-BAs~\cite{kang2018experimental, li2018high, tian2018unusual}.
Subsequent measurements under hydrostatic pressure revealed a rise and then a fall in thermal conductivity, providing experimental evidence for competition between three- and four-phonon scattering~\cite{li2022anomalous}.

At ambient pressure, however, a few room-temperature measurements of c-BAs exceed predictions for a defect-free crystal.
Calculations that include four-phonon scattering give room-temperature conductivities $\sim$1200~$\mathrm{W\,m^{-1}\,K^{-1}}$ for defect-free c-BAs~\cite{zhou2023extreme, han2022fourphonon}, whereas spatially resolved measurements obtained values of 1400--1600~$\mathrm{W\,m^{-1}\,K^{-1}}$ across extended regions of a single crystal at 293~K~\cite{xiang2026slow}.
In a comparison across boron isotope compositions, Kim \textit{et al.} likewise measured conductivities 5\%--10\% above their corresponding calculations~\cite{kim2025isotope}.
The direction of this discrepancy is significant, because at a given temperature and isotopic composition, residual defects introduce additional phonon scattering and would ordinarily lower the measured thermal conductivity relative to that of a defect-free crystal~\cite{zheng2018antisite, shi2025formation}.
Previous work has examined how the predicted conductivity depends on the choice of exchange-correlation ($xc$) functional~\cite{zhou2023extreme, wei2024hierarchy} and on the treatment of anharmonicity at finite temperature~\cite{ouyang2022accurate}.
It remains unclear how much of the discrepancy between calculated and measured conductivities can be traced to the underlying harmonic phonon spectrum.

Here we show that the harmonic phonon spectrum can substantially alter the strength of anharmonic scattering in c-BAs even when the available scattering phase space changes little.
The widely used Perdew-Burke-Ernzerhof (PBE) generalized gradient approximation (GGA)~\cite{perdew1996generalized} systematically underestimates the optical phonon frequencies, a deficiency largely remedied by the more physically constrained regularized-restored SCAN ($\mathrm{r}^{2}\mathrm{SCAN}$) meta-GGA ~\cite{furness2020accurate,furness2022construction}.
For acoustic phonons between 4 and 8~THz, the two functionals yield remarkably similar mean unweighted phase space for both three- and four-phonon processes.
Yet $\mathrm{r^{2}SCAN}$ predicts weaker scattering in both channels, despite its larger cubic and quartic force-constant norms.
Exchanging the harmonic inputs between the functionals while holding the anharmonic force constants fixed confirms that the harder spectrum weakens acoustic phonon scattering and raises the thermal conductivity.
The resulting conductivity of 1649~$\mathrm{W\,m^{-1}\,K^{-1}}$ at 300~K is consistent with the high values reported in the latest experimental measurements~\cite{xiang2026slow}. It also illustrates how an \textit{ab initio} calculation can capture the restrictions on allowed phonon collisions and still underestimate heat conduction by overestimating the strength of those collisions.

\begin{figure}[ht!]
\includegraphics[width=8.6cm]{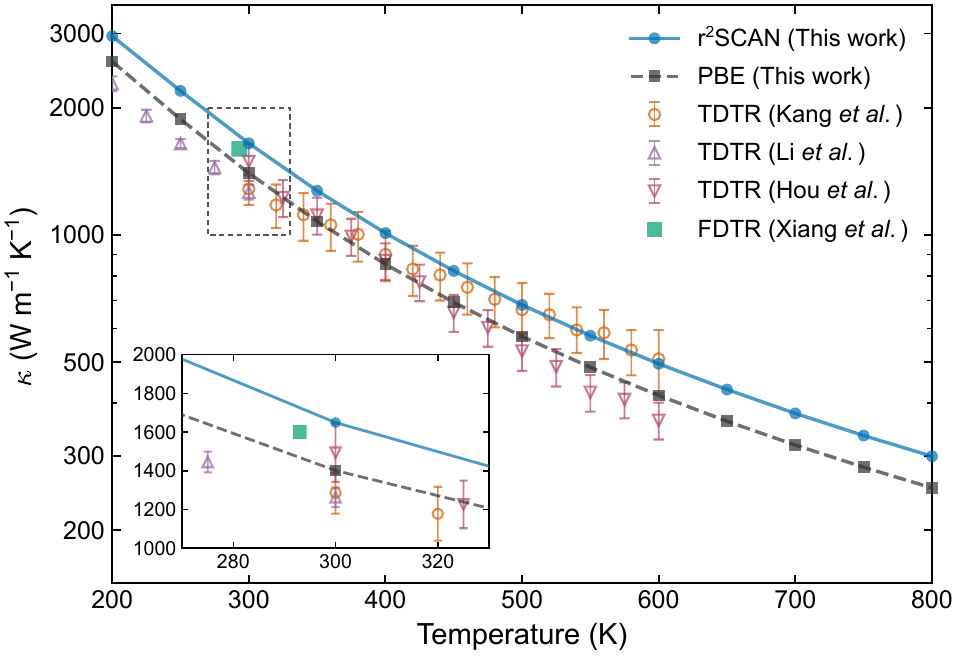}
\caption{\textbf{Temperature-dependent lattice thermal conductivity of c-BAs from theory and experiment.}
    This work uses natural isotope abundances and includes iterative three- and four-phonon transport.
    The TDTR data are from Kang \textit{et al.}~\cite{kang2018experimental} and the ambient-pressure series of Li \textit{et al.}~\cite{li2022anomalous}.
    Inverted triangles denote TDTR measurements on a single $^{11}$B-enriched crystal reported by Hou \textit{et al.}~\cite{hou2025strong}.
    The representative frequency-domain thermoreflectance (FDTR) solid square marker marks the upper limit of the thermal conductivity range mapped at 293 K by Xiang \textit{et al.}~\cite{xiang2026slow}.
}
\label{fig:TC}
\end{figure}

In Fig.~\ref{fig:TC}, we compare two \textit{ab initio} predictions of the lattice thermal conductivity of c-BAs, separately computing the harmonic and anharmonic interatomic force constants for each $xc$ functional.
At room temperature, the PBE gives 1401~$\mathrm{W\,m^{-1}\,K^{-1}}$, while the $\mathrm{r^{2}SCAN01}$ variant (hereafter $\mathrm{r^{2}SCAN}$) gives 1649~$\mathrm{W\,m^{-1}\,K^{-1}}$. For completeness, results obtained with the simpler and less commonly used local density approximation (LDA) \cite{perdew1992accurate} are presented in Appendix II. 
The difference of 248~$\mathrm{W\,m^{-1}\,K^{-1}}$ is comparable to the gap between earlier theoretical predictions~\cite{feng2017four, shi2025formation, wei2024hierarchy} and the high thermal conductivity in spatially resolved measurements on a single crystal~\cite{xiang2026slow}.
The thermal conductivity predicted with $\mathrm{r^{2}SCAN}$ is higher than that from PBE throughout the calculated temperature range.
The predicted conductivity of 1649~$\mathrm{W\,m^{-1}\,K^{-1}}$ at 300~K is close to the upper end of the range reported by Xiang \textit{et al.}~\cite{xiang2026slow}.
Previous TDTR measurements~\cite{kang2018experimental, li2022anomalous} gave lower thermal conductivities than the $\mathrm{r^{2}SCAN}$ prediction.
These lower values are consistent with additional scattering by defects.
The spread of measured values makes it difficult to identify an intrinsic benchmark from transport measurements alone~\cite{li2018high, kang2018experimental, tian2018unusual, niyikiza2025thermal}.
We therefore tested the two harmonic spectra against independent measurements.

\begin{figure}
    \includegraphics[width=8.6cm]{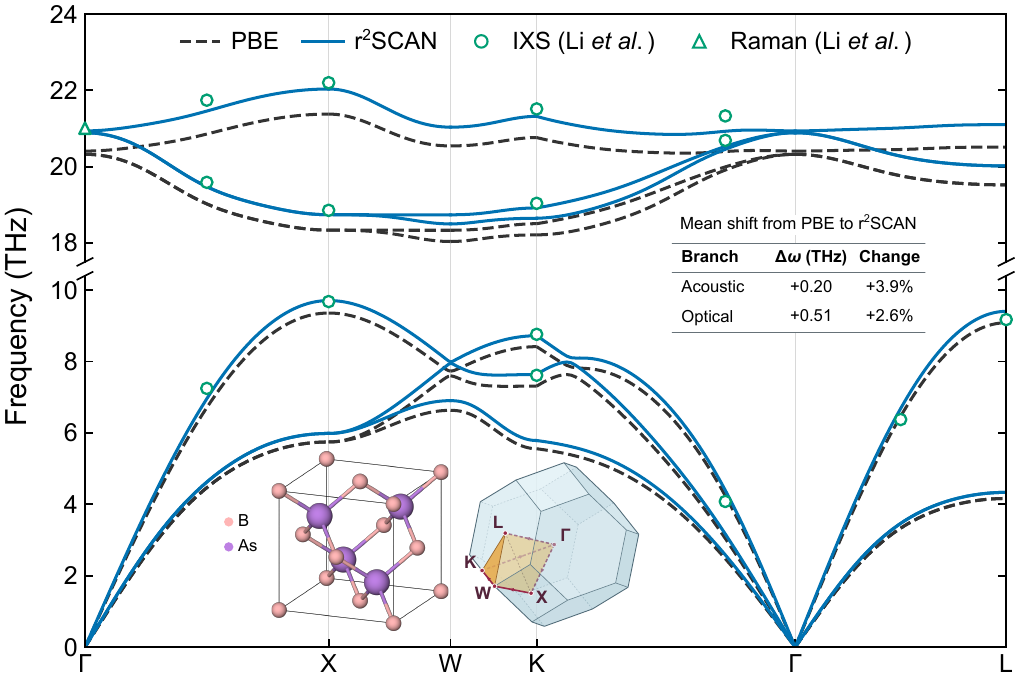}
    \caption{\textbf{Measured and calculated phonon dispersions in c-BAs.}
    Ambient-pressure phonon dispersions at the independently relaxed geometries.
    Symbols denote inelastic X-ray scattering (IXS) and Raman measurements by Li \textit{et al.}~\cite{li2022anomalous}.
    The break in the frequency axis separates the acoustic and optical branches.
    }
    \label{fig:disp}
\end{figure}

Harmonic spectroscopy offers a test independent of thermal transport.
In Fig.~\ref{fig:disp}, $\mathrm{r^{2}SCAN}$ predicts higher phonon frequencies than PBE.
The increase in phonon frequency is larger in absolute terms for the optical branches.
At the $X$ point of the first Brillouin zone, the measured upper optical frequency is about 22.2~THz~\cite{li2022anomalous}.
The PBE harmonic dispersion by Wei \textit{et al.} places this mode at $\sim$21.8~THz~\cite{wei2024hierarchy}, whereas our PBE calculation gives 21.4~THz.
The $\mathrm{r^{2}SCAN}$ calculation yields 22.04~THz, which is much closer to the measured frequency.
The lower optical branch at $X$ shows the same trend.
Both $xc$ functionals reproduce the large acoustic--optical gap.
The $xc$ functionals differ in how closely they reproduce the frequencies within each branch.
Measurements of the lattice constant and electronic permittivity provide two further tests.
Continuous rotation electron diffraction mapped the three-dimensional reciprocal lattice of a c-BAs single crystal and, together with powder X-ray diffraction, yielded a lattice constant of $4.7800 \pm 0.0006$~\r A~\cite{ren2026beyond}.
Relative to this experimental reference, the relaxed lattice constant is 0.25\% larger with $\mathrm{r^{2}SCAN}$ (4.7918~\r A) and 0.61\% larger with PBE (4.8091~\r A).
The larger lattice constant is expected to soften the phonon dispersion~\cite{li2022anomalous}.
The measured near-infrared refractive index, $3.04 \pm 0.02$~\cite{song2020optical}, gives an electronic permittivity of $9.24 \pm 0.12$, compared with 9.83 and 9.33 from PBE and $\mathrm{r^{2}SCAN}$, respectively.
The measured optical phonon frequencies, lattice constant, and electronic permittivity all agree more closely with $\mathrm{r^{2}SCAN}$ than with PBE.

The PBE phonon frequencies differ slightly from the measured frequencies in Fig.~\ref{fig:disp}.
Previous calculations attributed differences in thermal conductivity between $xc$ functionals primarily to anharmonic interactions~\cite{zhou2023extreme, wei2024hierarchy}.
We tested whether the anharmonic force constants alone could explain the weaker acoustic phonon scattering predicted by $\mathrm{r^{2}SCAN}$.
Despite its weaker phonon scattering, $\mathrm{r^{2}SCAN}$ gives larger real-space cubic and quartic force-constant norms than PBE.
The respective increases are 4.7\% and 4.3\% (Appendix Table~\ref{tab:cubic-quatic}).
When combined with the PBE harmonic inputs, those forces strengthen both three- and four-phonon scattering and lower thermal conductivity by 137~$\mathrm{W\,m^{-1}\,K^{-1}}$.
Keeping the very same anharmonic forces and switching to the $\mathrm{r^{2}SCAN}$ harmonic inputs raises thermal conductivity by 385~$\mathrm{W\,m^{-1}\,K^{-1}}$.
The change in the harmonic spectrum more than offsets the effect of the larger anharmonic force constants.
It also lowers the phonon scattering rates (Appendix Table~\ref{t:hybrid}), so the increased thermal conductivity cannot be accounted for solely by higher phonon group velocities.

This reversal links the thermal conductivity difference to the harmonic spectrum.
The measured and calculated dispersions agree on the large frequency gap between acoustic and optical modes in c-BAs.
The large acoustic--optical gap restricts AAO processes, whereas the narrow optical bandwidth confines AOO processes to low-frequency acoustic phonons~\cite{lindsay2013first, ravichandran2019non}.
Within the remaining scattering channels, lower-frequency modes have larger vibrational amplitudes and higher thermal occupations.
The harmonic phonon spectrum therefore enters twice: once in selecting possible collisions and again in setting their strength~\cite{feng2016quantum, han2022fourphonon}.
A benchmark based on a phonon spectrum that is too soft can overestimate scattering even if it includes the relevant anharmonic forces.

\begin{figure*}
    \includegraphics[width=16cm]{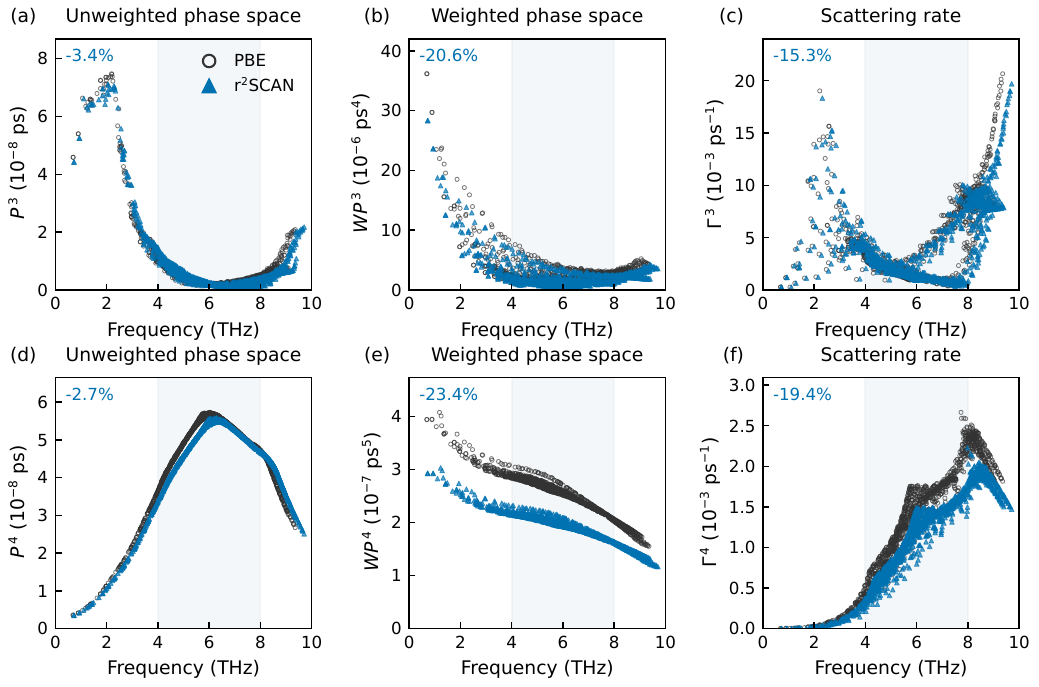}
    \caption{\textbf{Harmonic weights amplify slight spectral shifts.}
    Ordinary phase space ($P$), weighted phase space ($WP$), and scattering rate for acoustic phonon modes at 300~K.
    (a)--(c) three-phonon processes. (d)--(f) four-phonon processes.
    Shading marks 4--8~THz.
    Percentages give the change from PBE to $\mathrm{r^{2}SCAN}$ relative to PBE.}
    \label{fig:PS-WPS}
\end{figure*}

The distinction is clearest for acoustic phonons between 4 and 8~THz, a frequency range previously identified as important for thermal transport in c-BAs~\cite{ravichandran2019non}.
The unweighted phase space measures the scattering processes allowed by energy and momentum conservation~\cite{lindsay2008three}.
As shown in Fig.~\ref{fig:PS-WPS}(a,d), it decreases by only 3.4\% and 2.7\% between the two $xc$ functionals for both three- and four-phonon processes.
Weighting the allowed processes by the occupations and inverse frequencies of the participating modes reveals a much larger difference.
The weighted phase spaces fall by 20.6\% and 23.4\% for three-phonon and four-phonon processes, respectively.
Correspondingly, the three-phonon and four-phonon scattering rates fall by 15.3\% and 19.4\%.
The scattering rates thus fall along with the weighted phase space despite the larger anharmonic force-constant norms.

The inverse-frequency weight follows from quantizing the lattice vibrations.
Each mass-weighted normal coordinate contributes a factor $\sqrt{\hbar/(2\omega)}$, with $\omega$ the phonon frequency, to the scattering matrix element~\cite{feng2016quantum}.
Squaring it in the transition probability gives a factor proportional to $1/\omega$ for each participating mode~\cite{han2022fourphonon}.
For a four-phonon event, the resulting weight is $1/(\omega_{1}\omega_{2}\omega_{3}\omega_{4})$, so modest increases in several mode frequencies can together reduce the weight of a collision.
At fixed temperature, a higher mode frequency also lowers its thermal occupation.
The resulting change in the occupation factor depends on the scattering channel.
For acoustic modes that lie within the 4--8~THz window in both spectra, inverse-frequency weights account for the largest share of the reduction in three-phonon weighted phase space, contributing approximately 11 percentage points.
Thermal occupations and energy-conservation weights each contribute about 4 percentage points.
A frequency shift too small to close a scattering channel can therefore still lengthen the phonon lifetime.

Earlier work recognized the importance of acoustic and optical frequencies under pressure~\cite{li2022anomalous, ravichandran2019non}, and showed that the predicted thermal conductivity depends on the $xc$ functional~\cite{wei2024hierarchy}.
These studies linked changes in thermal conductivity to the acoustic--optical gap and the anharmonic force constants.
Our ambient-pressure comparison identifies a further contribution from the absolute phonon frequencies.
The softer PBE spectrum gives excessive statistical weight to scattering, and replacing its harmonic inputs reverses the thermal conductivity change produced by the anharmonic forces alone.
An overly soft harmonic spectrum can therefore bias the calculated thermal conductivity downwards.
The absolute frequencies of the modes involved in scattering provide an independent check on such predictions.
Previous studies have also reported underestimated optical frequencies for some compounds~\cite{he2014accuracy, ning2022reliable}.
For these compounds, spectroscopy could test whether errors in the harmonic spectrum contribute to an underestimate of thermal conductivity.

The distinction between the weight of a collision and its anharmonic coupling is equally important.
Li \textit{et al.} attributed the initial rise in conductivity under hydrostatic pressure to a widening acoustic--optical gap and weaker four-phonon scattering.
They linked the subsequent fall to stronger three-phonon scattering as the acoustic branches separate~\cite{li2022anomalous}.
Consider an acoustic phonon scattering from an optical phonon, $A+O \rightarrow A^{\prime}+O^{\prime}$.
A common upward shift of the two optical frequencies cancels from their energy difference.
The collision can still conserve energy, yet its weight changes because the incoming optical mode is less populated and the two optical modes contribute a smaller inverse-frequency product.
A wider gap alone therefore cannot establish why this channel weakens.

Changing the atomic masses provides an independent way to test how phonon frequencies affect scattering.
Wang \textit{et al.} predicted a 20.4\% thermal conductivity increase when the boron mass was artificially reduced to 7~amu, below the masses of both stable boron isotopes $^{10}$B and $^{11}$B~\cite{wang2025atomic, kim2025isotope}.
In our calculation, a 5\% reduction in the boron mass raises the room-temperature thermal conductivity by only 2.72\%.
Boron motion contributes strongly to the optical branches, whereas arsenic atoms contribute strongly to acoustic vibrations~\cite{wang2025atomic}.
The optical shift reduces the weighted phase space of collisions involving two acoustic and two optical phonons by 13.2\%, but the total four-phonon rate of the 4--8~THz acoustic modes falls by only 2.75\%.
Reducing both atomic masses by 5\% or increasing the harmonic stiffness at fixed mass raises every mode frequency by the same 2.60\%.
The corresponding thermal conductivities rise by 3.66\% and 20.09\%, respectively.
The two crystals have the same group velocities and weighted phase spaces.
The lighter masses also increase the mass-normalized anharmonic matrix elements, offsetting much of the gain in phonon lifetime.
Reducing the masses therefore yields a smaller conductivity gain than increasing the harmonic stiffness.
Identical harmonic dispersions can thus give different thermal conductivity responses when the mass dependence of the anharmonic coupling differs.

\section*{Conclusions}

In c-BAs, the harmonic phonon spectrum constrains which phonon collisions can occur and modulates how strongly they relax the heat current.
Holding the cubic and quartic force constants fixed revealed the second effect.
Switching to the harder harmonic spectrum weakened phonon scattering even though the two spectra allowed a similar range of collisions among acoustic modes.
The shifts in frequency changed the phonon occupations and reduced the inverse-frequency weights of the participating modes.
With the spectrum that more closely reproduces the measured optical branches, we obtain an intrinsic conductivity of 1649~$\mathrm{W\,m^{-1}\,K^{-1}}$ at 300~K, close to the upper limit of the spatially resolved measurements~\cite{xiang2026slow}.
Phonon spectroscopy offers a way to test thermal transport predictions for other crystals with high thermal conductivity.
When an \textit{ab initio} calculation underestimates thermal conductivity, measured frequencies of the modes involved in scattering can reveal whether its harmonic spectrum is too soft.

\section*{Methods}

\textbf{Electronic structure and harmonic forces.}
We performed all \textit{ab initio} calculations with a locally modified version of the \texttt{Quantum ESPRESSO} package~\cite{giannozzi2009quantum}.
The two calculations used the PBE~\cite{perdew1996generalized} and the $\mathrm{r^{2}SCAN01}$ variant~\cite{furness2022construction} of the $\mathrm{r^{2}SCAN}$ meta-GGA~\cite{furness2020accurate}.
Each calculation used its self-consistent optimized lattice structure and pseudopotentials.
For the PBE calculations, we used scalar-relativistic optimized norm-conserving Vanderbilt (ONCV) pseudopotentials for B and As from \texttt{PseudoDojo}~\cite{van2018pseudodojo}.
For $\mathrm{r^{2}SCAN01}$, we regenerated both pseudopotentials from their PBE counterparts using \texttt{METAPSP}~\cite{hamann2013optimized,metapsp}.
For both elements, we used the \texttt{METAPSP} model-core settings to include the core charge and kinetic-energy density.
The implementation of density functional perturbation theory (DFPT)~\cite{baroni2001phonons} in Quantum ESPRESSO was extended to support $\mathrm{r^{2}SCAN}$ for the calculation of dynamical matrices, the electronic dielectric tensor, and Born effective charges.
We used electronic $\mathbf{k}$-point and phonon $\mathbf{q}$-point meshes of $12\times12\times12$ and $6\times6\times6$, respectively.

\textbf{Anharmonic forces and their exchange.}
We obtained the cubic and quartic force constants by finite differences~\cite{li2014shengbte, han2022fourphonon}.
We generated the displaced configurations in supercells of size $4\times4\times4$.
The calculated quartic force constants are sensitive to the displacement amplitude~\cite{zhou2023extreme, sun2025phonon}, and the value of 0.02~\r A was finally adopted to ensure convergence.
For the displaced-configuration calculations, we used the $\Gamma$ point, wavefunction and density cutoffs of 100 and 1600~Ry, a $540^{3}$ dense fast Fourier transform grid, and a self-consistency threshold of $10^{-14}$~Ry. 

\textbf{Thermal conductivity calculation.}
We solved the linearized phonon Boltzmann transport equation iteratively with three- and four-phonon processes using an accelerated implementation of the \texttt{FourPhonon} package~\cite{feng2016quantum, feng2017four, han2022fourphonon}.
The iteration included both sets of phonon couplings as well as scattering from naturally occurring isotopes.
We represented the energy-conservation delta function by adaptive Gaussian broadening with a scale factor of 1.0.
Room-temperature $\mathbf{q}$-mesh tests extended from $4^{3}$ to $24^{3}$ (Appendix Figure~\ref{fig:conv-TC-mesh}).
The final $24^{3}$ $\mathbf{q}$-mesh was adopted for all the calculations to ensure convergence.
For Fig.~\ref{fig:PS-WPS}, we selected all acoustic modes in the 4--8~THz window independently for the PBE and $\mathrm{r^{2}SCAN}$ spectra.
For each spectrum, we averaged the unweighted phase space, weighted phase space and scattering rate over the selected modes, weighting each mode by the full-grid multiplicity of its wavevector.
The percentages in Fig.~\ref{fig:PS-WPS} give the change in each mean relative to PBE and thus compare the same frequency window, not necessarily the same modes.
By contrast, to separate the contributions of inverse frequencies, thermal occupations and energy-conservation weights to the change in weighted phase space, we used only the 812 acoustic modes that fall within this window in both spectra.

\textbf{Weights of individual phonon collisions.}
For a target phonon mode $\lambda \equiv (\mathbf{q},s)$, $P_\lambda^{(m)}$ and $\mathit{WP}_\lambda^{(m)}$ denote the ordinary and weighted phase spaces of order $m$, with $m=3$ or $m=4$.
$N_q$ is the number of wavevectors on the full first Brillouin zone mesh and $N_b$ the number of phonon branches.
For channel $c$, $\mathcal E_{\lambda c}$ contains the phonon scattering events allowed by the energy window and momentum conservation.
The corresponding difference of angular frequencies is $\Delta\omega_{e}$.
Each accepted event contributes the adaptive Gaussian weight $\delta_{\sigma_{e}}(\Delta\omega_{e})$~\cite{li2014shengbte, li2020thermal}.
The thermal occupation of phonon mode $i$ is $n_{i}=[\exp(\hbar\omega_{i}/k_\mathrm{B}T)-1]^{-1}$.

\textit{Three-phonon processes.}
The channels are absorption $(+, \lambda+1 \rightarrow 2)$ and decay $(-, \lambda \rightarrow 1 + 2)$.
With $a_{+}=1$ and $a_{-}=1/2$ to account for interchange of the two decay products, we obtain the unweighted phase space
\begin{align}
P^{(3)}_\lambda
&= \frac{2}{3N_q^2N_b^3}
   \sum_{c\in\{+,-\}} a_c
   \sum_{e\in\mathcal E_{\lambda c}}
   \delta_{\sigma_e}(\Delta\omega_e),
   \label{eq:PS3}\\
\intertext{and the weighted phase space,}
\mathit{WP}^{(3)}_\lambda(T)
&= \frac{1}{N_q}
   \sum_{c\in\{+,-\}} a_c
   \sum_{e\in\mathcal E_{\lambda c}}
   \frac{\mathcal B_{c,e}(T)}
   {\omega_\lambda\omega_1\omega_2}
   \,\delta_{\sigma_e}(\Delta\omega_e).
   \label{eq:WPS3}
\end{align}
The Bose factors are $\mathcal B_{+,e}=n_1-n_2$ and $\mathcal B_{-,e}=1+n_1+n_2$.

\textit{Four-phonon processes.}
The channels $\mathcal{C}_4=\{++,+-,--\}$ correspond to $\lambda+1+2 \rightarrow 3$, $\lambda+1 \rightarrow 2+3$, and $\lambda \rightarrow 1+2+3$, respectively.
Interchanging equivalent partners gives the same event and is counted only once in $\mathcal{E}_{\lambda c}$.  
\begin{align}
P^{(4)}_\lambda
 &= \frac{6}{7N_q^3N_b^4}\sum_{c\in\mathcal C_4}
    \sum_{e\in\mathcal E_{\lambda c}}\delta_{\sigma_e}(\Delta\omega_e),\\
\mathit{WP}^{(4)}_\lambda(T)
 &= \frac{1}{N_q^2}\sum_{c\in\mathcal C_4}
    \sum_{e\in\mathcal E_{\lambda c}}
    \frac{\mathcal B_{c,e}(T)}{\omega_\lambda\omega_1\omega_2\omega_3}
    \,\delta_{\sigma_e}(\Delta\omega_e).
\end{align}
The three Bose factors, with incoming and outgoing partners numbered as above, are
\begin{align*}
\mathcal B_{++,e} &= n_1n_2(1+n_3)-(1+n_1)(1+n_2)n_3,\\
\mathcal B_{+-,e} &= n_1(1+n_2)(1+n_3)-(1+n_1)n_2n_3,\\
\mathcal B_{--,e} &= (1+n_1)(1+n_2)(1+n_3)-n_1n_2n_3.
\end{align*}

\textit{Sensitivity to phonon frequency shifts.}
Hardening reduces the occupation of a mode at fixed temperature, since $\partial n_{i}/\partial \omega_{i} = -(\hbar/k_\mathrm{B}T)n_{i}(1+n_{i})$.
Its effect on the factor $\mathcal{B}_{c,e}$ depends on which partners harden and on the channel.
The inverse-frequency weight $D_m = 1/(\omega_{\lambda}\Pi_{i=1}^{m-1}\omega_{i})$ has a simpler dependence.
For a fixed event and small frequency shifts,
\begin{align}
\frac{\mathrm dD_3}{D_3} &= -\frac{\mathrm d\omega_\lambda}{\omega_\lambda}
 -\frac{\mathrm d\omega_1}{\omega_1}-\frac{\mathrm d\omega_2}{\omega_2},\\
\frac{\mathrm dD_4}{D_4} &= -\frac{\mathrm d\omega_\lambda}{\omega_\lambda}
 -\frac{\mathrm d\omega_1}{\omega_1}-\frac{\mathrm d\omega_2}{\omega_2}
 -\frac{\mathrm d\omega_3}{\omega_3}.
\end{align}
Therefore, if several participating modes harden, their fractional frequency shifts add to first order, reducing the inverse-frequency weight.

\section*{Data availability}
The code used for the calculations and the data underlying the figures are available from the corresponding author upon reasonable request.

\section*{Author contributions}

S.L. conceived the study and designed the methodology.
S.L. and J.Z. prepared the first draft of the manuscript.
All authors contributed to the scientific discussion throughout the study.
All authors reviewed and approved the manuscript.

\section*{Competing interests}

The authors declare no competing interests.

\section*{Additional information}

\textbf{Correspondence and requests for materials} should be addressed to S.L. and J.Z.

\section*{Disclosure of AI use}

Agentic AI workflows with careful human supervision and instructions were used for code design. All results are reproducible and verifiable and were carefully reviewed and refined by the authors.

\bibliography{sn-bibliography}%

@article{van2020co,
  title={Co-designing electronics with microfluidics for more sustainable cooling},
  author={van Erp, Remco and Soleimanzadeh, Reza and Nela, Luca and Kampitsis, Georgios and Matioli, Elison},
  journal={Nature},
  volume={585},
  number={7824},
  pages={211--216},
  year={2020},
  doi={10.1038/s41586-020-2666-1},
  url={https://doi.org/10.1038/s41586-020-2666-1},
}

@article{yan2012graphene,
  title={Graphene quilts for thermal management of high-power {GaN} transistors},
  author={Yan, Zhong and Liu, Guanxiong and Khan, Javed M. and Balandin, Alexander A.},
  journal={Nat. Commun.},
  volume={3},
  number={1},
  pages={827},
  year={2012},
  doi={10.1038/ncomms1828},
  url={https://doi.org/10.1038/ncomms1828},
}

@article{kang2021integration,
  title={Integration of boron arsenide cooling substrates into gallium nitride devices},
  author={Kang, Joon Sang and Li, Man and Wu, Huan and Nguyen, Huuduy and Aoki, Toshihiro and Hu, Yongjie},
  journal={Nat. Electron.},
  volume={4},
  number={6},
  pages={416--423},
  year={2021},
  doi={10.1038/s41928-021-00595-9},
  url={https://doi.org/10.1038/s41928-021-00595-9},
}

@article{lindsay2013first,
  title={First-principles determination of ultrahigh thermal conductivity of boron arsenide: {A} competitor for diamond?},
  author={Lindsay, Lucas and Broido, D. A. and Reinecke, T. L.},
  journal={Phys. Rev. Lett.},
  volume={111},
  number={2},
  pages={025901},
  year={2013},
  doi={10.1103/PhysRevLett.111.025901},
  url={https://doi.org/10.1103/PhysRevLett.111.025901},
}

@article{feng2016quantum,
  title={Quantum mechanical prediction of four-phonon scattering rates and reduced thermal conductivity of solids},
  author={Feng, Tianli and Ruan, Xiulin},
  journal={Phys. Rev. B},
  volume={93},
  number={4},
  pages={045202},
  year={2016},
  doi={10.1103/PhysRevB.93.045202},
  url={https://doi.org/10.1103/PhysRevB.93.045202},
}

@article{feng2017four,
  title={Four-phonon scattering significantly reduces intrinsic thermal conductivity of solids},
  author={Feng, Tianli and Lindsay, Lucas and Ruan, Xiulin},
  journal={Phys. Rev. B},
  volume={96},
  number={16},
  pages={161201},
  year={2017},
  doi={10.1103/PhysRevB.96.161201},
  url={https://doi.org/10.1103/PhysRevB.96.161201},
}

@article{kang2018experimental,
  title={Experimental observation of high thermal conductivity in boron arsenide},
  author={Kang, Joon Sang and Li, Man and Wu, Huan and Nguyen, Huuduy and Hu, Yongjie},
  journal={Science},
  volume={361},
  number={6402},
  pages={575--578},
  year={2018},
  doi={10.1126/science.aat5522},
  url={https://doi.org/10.1126/science.aat5522},
}

@article{li2018high,
  title={High thermal conductivity in cubic boron arsenide crystals},
  author={Li, Sheng and Zheng, Qiye and Lv, Yinchuan and Liu, Xiaoyuan and Wang, Xiqu and Huang, Pinshane Y. and Cahill, David G. and Lv, Bing},
  journal={Science},
  volume={361},
  number={6402},
  pages={579--581},
  year={2018},
  doi={10.1126/science.aat8982},
  url={https://doi.org/10.1126/science.aat8982},
}

@article{perdew1992accurate,
  title={Accurate and simple analytic representation of the electron-gas correlation energy},
  author={Perdew, John P. and Wang, Yue},
  journal={Physical Review B},
  volume={45},
  number={23},
  pages={13244--13249},
  year={1992},
  doi={10.1103/PhysRevB.45.13244}
}

@article{ruf2001phonon,
  title={Phonon dispersion curves in wurtzite-structure {GaN} determined by inelastic x-ray scattering},
  author={Ruf, T. and Serrano, J. and Cardona, M. and Pavone, P. and Pabst, M. and Krisch, M. and D'Astuto, M. and Suski, T. and Grzegory, I. and Leszczynski, M.},
  journal={Phys. Rev. Lett.},
  volume={86},
  number={5},
  pages={906},
  year={2001},
  doi={10.1103/PhysRevLett.86.906},
  url={https://doi.org/10.1103/PhysRevLett.86.906},
}

@article{zhang1997raman,
  title={Raman spectra of isotopic {GaN}},
  author={Zhang, J. M. and Ruf, T. and Cardona, M. and Ambacher, O. and Stutzmann, M. and Wagner, J.-M. and Bechstedt, F.},
  journal={Phys. Rev. B},
  volume={56},
  number={22},
  pages={14399},
  year={1997},
  doi={10.1103/PhysRevB.56.14399},
  url={https://doi.org/10.1103/PhysRevB.56.14399},
}

@article{borcherds1975phonon,
  title={Phonon dispersion curves in indium phosphide},
  author={Borcherds, P. H. and Alfrey, G. F. and Woods, A. D. B. and Saunderson, D. H.},
  journal={J. Phys. C: Solid State Phys.},
  volume={8},
  number={13},
  pages={2022--2030},
  year={1975},
  doi={10.1088/0022-3719/8/13/011},
  url={https://doi.org/10.1088/0022-3719/8/13/011},
}

@article{tian2018unusual,
  title={Unusual high thermal conductivity in boron arsenide bulk crystals},
  author={Tian, Fei and Song, Bai and Chen, Xi and Ravichandran, Navaneetha K. and Lv, Yinchuan and Chen, Ke and Sullivan, Sean and Kim, Jaehyun and Zhou, Yuanyuan and Liu, Te-Huan and Goni, Miguel and Ding, Zhiwei and Sun, Jingying and Udalamatta Gamage, Geethal Amila Gamage and Sun, Haoran and Ziyaee, Hamidreza and Huyan, Shuyuan and Deng, Liangzi and Zhou, Jianshi and Schmidt, Aaron J. and Chen, Shuo and Chu, Ching-Wu and Huang, Pinshane Y. and Broido, David and Shi, Li and Chen, Gang and Ren, Zhifeng},
  journal={Science},
  volume={361},
  number={6402},
  pages={582--585},
  year={2018},
  doi={10.1126/science.aat7932},
  url={https://doi.org/10.1126/science.aat7932},
}

@article{zheng2018antisite,
  title={Antisite pairs suppress the thermal conductivity of {BAs}},
  author={Zheng, Qiang and Polanco, Carlos A. and Du, Mao-Hua and Lindsay, Lucas R. and Chi, Miaofang and Yan, Jiaqiang and Sales, Brian C.},
  journal={Phys. Rev. Lett.},
  volume={121},
  number={10},
  pages={105901},
  year={2018},
  doi={10.1103/PhysRevLett.121.105901},
  url={https://doi.org/10.1103/PhysRevLett.121.105901},
}

@article{xiang2026slow,
  title={Slow thermalization and long-lived coherence across acoustic phonon branches in {BAs}},
  author={Xiang, Zeyu and Peng, Ying and Niyikiza, Ange Benise and Zhang, Fanghao and Li, Haoyuan and Sato, Takahiro and Linker, Thomas and Sun, Yanwen and Henstridge, Meredith and Esposito, Vincent and Cotter, James F. and Zhu, Diling and Ren, Zhifeng and Liao, Bolin},
  journal={arXiv},
  pages={2609.13541},
  year={2026},
  doi={10.48550/arXiv.2609.13541},
  url={https://arxiv.org/abs/2609.13541},
  eprint={2609.13541},
  archivePrefix={arXiv},
  primaryClass={cond-mat.mtrl-sci},
}

@article{niyikiza2025thermal,
  title={Thermal conductivity of boron arsenide above 2100 {W} per meter per {Kelvin} at room temperature},
  author={Niyikiza, Ange Benise and Xiang, Zeyu and Zhang, Fanghao and Pan, Fengjiao and Li, Chunhua and Delmont, Matthew and Broido, David and Peng, Ying and Liao, Bolin and Ren, Zhifeng},
  journal={Mater. Today},
  volume={90},
  pages={11--14},
  year={2025},
  doi={10.1016/j.mattod.2025.09.021},
  url={https://doi.org/10.1016/j.mattod.2025.09.021},
}

@article{ouyang2022accurate,
  title={Accurate description of high-order phonon anharmonicity and lattice thermal conductivity from molecular dynamics simulations with machine learning potential},
  author={Ouyang, Yulou and Yu, Cuiqian and He, Jia and Jiang, Pengfei and Ren, Weijun and Chen, Jie},
  journal={Phys. Rev. B},
  volume={105},
  number={11},
  pages={115202},
  year={2022},
  doi={10.1103/PhysRevB.105.115202},
  url={https://doi.org/10.1103/PhysRevB.105.115202},
}

@article{wei2024hierarchy,
  title={Hierarchy of exchange-correlation functionals in computing lattice thermal conductivities of rocksalt and zinc-blende semiconductors},
  author={Wei, Jiacheng and Xia, Zhonghao and Xia, Yi and He, Jiangang},
  journal={Phys. Rev. B},
  volume={110},
  number={3},
  pages={035205},
  year={2024},
  doi={10.1103/PhysRevB.110.035205},
  url={https://doi.org/10.1103/PhysRevB.110.035205},
}

@article{shi2025formation,
  title={Formation of native defects in boron arsenide and their impact on thermal conductivity},
  author={Shi, Yongbo and Zhu, Yuanxu and Song, Zihao and Su, Ye and Qian, Ping},
  journal={Phys. Rev. B},
  volume={112},
  number={21},
  pages={214110},
  year={2025},
  doi={10.1103/1zf8-g1mq},
  url={https://doi.org/10.1103/1zf8-g1mq},
}

@article{zhou2023extreme,
  title={Extreme sensitivity of higher-order interatomic force constants and thermal conductivity to the energy surface roughness of exchange-correlation functionals},
  author={Zhou, Hao and Zhou, Shuxiang and Hua, Zilong and Bawane, Kaustubh and Feng, Tianli},
  journal={Appl. Phys. Lett.},
  volume={123},
  number={19},
  pages={192201},
  year={2023},
  doi={10.1063/5.0173762},
  url={https://doi.org/10.1063/5.0173762},
}

@article{perdew1996generalized,
  title={Generalized gradient approximation made simple},
  author={Perdew, John P. and Burke, Kieron and Ernzerhof, Matthias},
  journal={Phys. Rev. Lett.},
  volume={77},
  number={18},
  pages={3865--3868},
  year={1996},
  doi={10.1103/PhysRevLett.77.3865},
  url={https://doi.org/10.1103/PhysRevLett.77.3865},
}

@article{furness2020accurate,
  title={Accurate and numerically efficient r$^{2}${SCAN} meta-generalized gradient approximation},
  author={Furness, James W. and Kaplan, Aaron D. and Ning, Jinliang and Perdew, John P. and Sun, Jianwei},
  journal={J. Phys. Chem. Lett.},
  volume={11},
  number={19},
  pages={8208--8215},
  year={2020},
  doi={10.1021/acs.jpclett.0c02405},
  url={https://doi.org/10.1021/acs.jpclett.0c02405},
}

@article{furness2022construction,
  title={Construction of meta-{GGA} functionals through restoration of exact constraint adherence to regularized {SCAN} functionals},
  author={Furness, James W. and Kaplan, Aaron D. and Ning, Jinliang and Perdew, John P. and Sun, Jianwei},
  journal={J. Chem. Phys.},
  volume={156},
  number={3},
  pages={034109},
  year={2022},
  doi={10.1063/5.0073623},
  url={https://doi.org/10.1063/5.0073623},
}

@article{hou2025strong,
  title={Strong temperature dependence of thermal conductivity in high-purity cubic boron arsenide},
  author={Hou, Songrui and Pan, Fengjiao and Shi, Xinping and Angeles, Frank and Gamage, Geethal Amila and Sun, Haoran and Niyikiza, Benise A. and Nataj, Zahra Ebrahim and Kargar, Fariborz and Balandin, Alexander A. and Cahill, David G. and Li, Chen and Ren, Zhifeng and Wilson, Richard B.},
  journal={Phys. Rev. B},
  volume={111},
  number={23},
  pages={235203},
  year={2025},
  doi={10.1103/PhysRevB.111.235203},
  url={https://doi.org/10.1103/PhysRevB.111.235203},
}

@article{li2022anomalous,
  title={Anomalous thermal transport under high pressure in boron arsenide},
  author={Li, Suixuan and Qin, Zihao and Wu, Huan and Li, Man and Kunz, Martin and Alatas, Ahmet and Kavner, Abby and Hu, Yongjie},
  journal={Nature},
  volume={612},
  number={7940},
  pages={459--464},
  year={2022},
  doi={10.1038/s41586-022-05381-x},
  url={https://doi.org/10.1038/s41586-022-05381-x},
}

@article{song2020optical,
  title={Optical properties of cubic boron arsenide},
  author={Song, Bai and Chen, Ke and Bushick, Kyle and Mengle, Kelsey A. and Tian, Fei and Gamage, Geethal Amila Gamage Udalamatta and Ren, Zhifeng and Kioupakis, Emmanouil and Chen, Gang},
  journal={Appl. Phys. Lett.},
  volume={116},
  number={14},
  pages={141903},
  year={2020},
  doi={10.1063/5.0004666},
  url={https://doi.org/10.1063/5.0004666},
}

@article{ravichandran2019non,
  title={Non-monotonic pressure dependence of the thermal conductivity of boron arsenide},
  author={Ravichandran, Navaneetha K. and Broido, David},
  journal={Nat. Commun.},
  volume={10},
  number={1},
  pages={827},
  year={2019},
  doi={10.1038/s41467-019-08713-0},
  url={https://doi.org/10.1038/s41467-019-08713-0},
}

@article{han2022fourphonon,
  title={{FourPhonon}: {An} extension module to {ShengBTE} for computing four-phonon scattering rates and thermal conductivity},
  author={Han, Zherui and Yang, Xiaolong and Li, Wu and Feng, Tianli and Ruan, Xiulin},
  journal={Comput. Phys. Commun.},
  volume={270},
  pages={108179},
  year={2022},
  doi={10.1016/j.cpc.2021.108179},
  url={https://doi.org/10.1016/j.cpc.2021.108179},
}

@article{lindsay2008three,
  title={Three-phonon phase space and lattice thermal conductivity in semiconductors},
  author={Lindsay, Lucas and Broido, D. A.},
  journal={J. Phys.: Condens. Matter},
  volume={20},
  number={16},
  pages={165209},
  year={2008},
  doi={10.1088/0953-8984/20/16/165209},
  url={https://doi.org/10.1088/0953-8984/20/16/165209},
}

@article{he2014accuracy,
  title={Accuracy of generalized gradient approximation functionals for density-functional perturbation theory calculations},
  author={He, Lianhua and Liu, Fang and Hautier, Geoffroy and Oliveira, Micael J. T. and Marques, Miguel A. L. and Vila, Fernando D. and Rehr, J. J. and Rignanese, G.-M. and Zhou, Aihui},
  journal={Phys. Rev. B},
  volume={89},
  number={6},
  pages={064305},
  year={2014},
  doi={10.1103/PhysRevB.89.064305},
  url={https://doi.org/10.1103/PhysRevB.89.064305},
}

@article{ning2022reliable,
  title={Reliable lattice dynamics from an efficient density functional approximation},
  author={Ning, Jinliang and Furness, James W. and Sun, Jianwei},
  journal={Chem. Mater.},
  volume={34},
  number={6},
  pages={2562--2568},
  year={2022},
  doi={10.1021/acs.chemmater.1c03222},
  url={https://doi.org/10.1021/acs.chemmater.1c03222},
}

@article{wang2025atomic,
  title={Atomic mass engineering of ultra-high thermal conductivity in large bandgap materials: {A} case study with boron arsenide},
  author={Wang, Tingting and Li, Xiaozhe and Ju, Zhuo and Zhang, Gang and Ma, Dengke and Li, Wu and Zhang, Lifa},
  journal={Chin. Phys. Lett.},
  volume={42},
  number={7},
  pages={070802},
  year={2025},
  doi={10.1088/0256-307X/42/7/070802},
  url={https://doi.org/10.1088/0256-307X/42/7/070802},
}

@article{kim2025isotope,
  title={Isotope-enriched cubic boron arsenide with ultrahigh thermal conductivity},
  author={Kim, Jaehoon and Lee, Dongwook and Wu, Huan and Kang, Joon Sang},
  journal={Adv. Sci.},
  volume={12},
  number={25},
  pages={2502544},
  year={2025},
  doi={10.1002/advs.202502544},
  url={https://doi.org/10.1002/advs.202502544},
}

@article{giannozzi2009quantum,
  title={{QUANTUM ESPRESSO}: {A} modular and open-source software project for quantum simulations of materials},
  author={Giannozzi, Paolo and Baroni, Stefano and Bonini, Nicola and Calandra, Matteo and Car, Roberto and Cavazzoni, Carlo and Ceresoli, Davide and Chiarotti, Guido L. and Cococcioni, Matteo and Dabo, Ismaila and Dal Corso, Andrea and de Gironcoli, Stefano and Fabris, Stefano and Fratesi, Guido and Gebauer, Ralph and Gerstmann, Uwe and Gougoussis, Christos and Kokalj, Anton and Lazzeri, Michele and Martin-Samos, Layla and Marzari, Nicola and Mauri, Francesco and Mazzarello, Riccardo and Paolini, Stefano and Pasquarello, Alfredo and Paulatto, Lorenzo and Sbraccia, Carlo and Scandolo, Sandro and Sclauzero, Gabriele and Seitsonen, Ari P. and Smogunov, Alexander and Umari, Paolo and Wentzcovitch, Renata M.},
  journal={J. Phys.: Condens. Matter},
  volume={21},
  number={39},
  pages={395502},
  year={2009},
  doi={10.1088/0953-8984/21/39/395502},
  url={https://doi.org/10.1088/0953-8984/21/39/395502},
}

@article{van2018pseudodojo,
  title={The {PseudoDojo}: {Training} and grading a 85 element optimized norm-conserving pseudopotential table},
  author={van Setten, Michiel J. and Giantomassi, Matteo and Bousquet, Eric and Verstraete, Matthieu J. and Hamann, Don R. and Gonze, Xavier and Rignanese, G.-M.},
  journal={Comput. Phys. Commun.},
  volume={226},
  pages={39--54},
  year={2018},
  doi={10.1016/j.cpc.2018.01.012},
  url={https://doi.org/10.1016/j.cpc.2018.01.012},
}

@article{hamann2013optimized,
  title={Optimized norm-conserving {Vanderbilt} pseudopotentials},
  author={Hamann, Donald R.},
  journal={Phys. Rev. B},
  volume={88},
  number={8},
  pages={085117},
  year={2013},
  doi={10.1103/PhysRevB.88.085117},
  url={https://doi.org/10.1103/PhysRevB.88.085117},
}

@misc{metapsp,
  title={Accurate pseudopotentials for meta-{GGA} calculations},
  author={Hamann, D. R.},
  year={2024},
  howpublished={{METAPSP} technical documentation},
  url={https://github.com/azadoks/metapsp/blob/2804a22/README.md},
}

@article{baroni2001phonons,
  title={Phonons and related crystal properties from density-functional perturbation theory},
  author={Baroni, Stefano and de Gironcoli, Stefano and Dal Corso, Andrea and Giannozzi, Paolo},
  journal={Rev. Mod. Phys.},
  volume={73},
  number={2},
  pages={515--562},
  year={2001},
  doi={10.1103/RevModPhys.73.515},
  url={https://doi.org/10.1103/RevModPhys.73.515},
}

@article{li2014shengbte,
  title={{ShengBTE}: {A} solver of the {Boltzmann} transport equation for phonons},
  author={Li, Wu and Carrete, Jes{\'u}s and Katcho, Nebil A. and Mingo, Natalio},
  journal={Comput. Phys. Commun.},
  volume={185},
  number={6},
  pages={1747--1758},
  year={2014},
  doi={10.1016/j.cpc.2014.02.015},
  url={https://doi.org/10.1016/j.cpc.2014.02.015},
}

@article{sun2025phonon,
  title={Phonon thermal transport in two-dimensional gallium nitride: {Role} of higher-order phonon--phonon and phonon--electron scattering},
  author={Sun, Jianshi and Liu, Xiangjun and Xiong, Yucheng and Yao, Yuhang and Yang, Xiaolong and Shao, Cheng and Wang, Renzong and Li, Shouhang},
  journal={Appl. Phys. Lett.},
  volume={126},
  number={11},
  pages={112112},
  year={2025},
  doi={10.1063/5.0256246},
  url={https://doi.org/10.1063/5.0256246},
}

@article{li2020thermal,
  title={Thermal conductivity and {Lorenz} ratio of metals at intermediate temperatures with mode-level first-principles analysis},
  author={Li, Shouhang and Tong, Zhen and Zhang, Xinyu and Bao, Hua},
  journal={Phys. Rev. B},
  volume={102},
  number={17},
  pages={174306},
  year={2020},
  doi={10.1103/PhysRevB.102.174306},
  url={https://doi.org/10.1103/PhysRevB.102.174306},
}

@article{lin2026exceptional,
  author  = {Lin, Tong and Pan, Fengjiao and Ye, Gaihua and Sukumaran, Sanjna and Nnokwe, Cynthia and Niyikiza, Ange Benise and Smith, William A. and Bayne, Stephen B. and He, Rui and Ren, Zhifeng and Zhu, Hanyu},
  title   = {Exceptional Optical Phonon Coherence in Enriched Cubic Boron Arsenide via Suppression of Three-Phonon Scattering},
  journal = {Phys. Rev. Lett.},
  volume  = {136},
  number  = {11},
  pages   = {116903},
  year    = {2026},
  doi     = {10.1103/qysd-d6rn}
}

@article{chowdhury2009onchip,
  author  = {Chowdhury, Ihtesham and Prasher, Ravi and Lofgreen, Kelly and Chrysler, Gregory and Narasimhan, Sridhar and Mahajan, Ravi and Koester, David and Alley, Randall and Venkatasubramanian, Rama},
  title   = {On-chip cooling by superlattice-based thin-film thermoelectrics},
  journal = {Nat. Nanotechnol.},
  volume  = {4},
  number  = {4},
  pages   = {235--238},
  year    = {2009},
  doi     = {10.1038/nnano.2008.417}
}

@inproceedings{chen2025breaking,
  author    = {Chen, Yukai and Lofrano, Melina and Moolchandani, Diksha and Oprins, Herman and Van der Plas, Geert and Ryckaert, Julien and Biswas, Dwaipayan and Myers, James},
  title     = {Breaking Thermal Bottleneck in {3D} {HBM}-on-{GPU} Integration via System-Technology Co-Optimization},
  booktitle = {2025 IEEE Int. Electron Devices Meet. (IEDM)},
  pages     = {1--4},
  year      = {2025},
  publisher = {IEEE},
  doi       = {10.1109/IEDM50572.2025.11353711}
}

@inproceedings{kim2025demonstration,
  author    = {Kim, J.-K. and Woo, K. and Malakoutian, M. and Soman, R. and Yu, W. and Saraswat, D. and Lyu, J. and Meng, C. and Martinez, R. P. and Chowdhury, S.},
  title     = {Demonstration of the Dual Role of Topside Diamond as a Passivation Layer and Heat Spreader in {AlGaN/GaN} {HEMTs}},
  booktitle = {2025 IEEE Int. Electron Devices Meet. (IEDM)},
  pages     = {1--4},
  year      = {2025},
  publisher = {IEEE},
  doi       = {10.1109/IEDM50572.2025.11353601}
}

@article{ren2026beyond,
  title={Beyond Wisdom in {III--V} Optoelectronics: Physics-Enhanced Neural Networks Unveil the Role of Cubic Boron Arsenide},
  author={Ren, Wuyang and Zhou, Yongchun and Guo, Zhao and Zhang, Xuhao and Ren, Aobo and Shen, Kai and Sun, Qihao and Cheng, Keming and Sun, Yong and Qin, Jun and Tong, Xin and Li, Chuang and Guo, Daqian and Luo, Xiaorong and Tian, Fei and Wu, Jiang},
  journal={Adv. Mater.},
  volume={38},
  number={46},
  pages={e19860},
  year={2026},
  doi={10.1002/adma.202519860},
  url={https://doi.org/10.1002/adma.202519860},
}

\clearpage

\onecolumngrid
\appendix

\setcounter{figure}{0}
\setcounter{table}{0}
\renewcommand{\thefigure}{A\arabic{figure}}
\renewcommand{\thetable}{A\arabic{table}}
\renewcommand{\theHfigure}{appendix.\arabic{figure}}
\renewcommand{\theHtable}{appendix.\arabic{table}}
\ifappendixreview\hypersetup{hidelinks}\fi

\subsection*{Appendix I: Convergence test and benchmark}\label{secA1}

\begin{figure}[ht!]
    \centering
    \includegraphics[width=8.6cm]{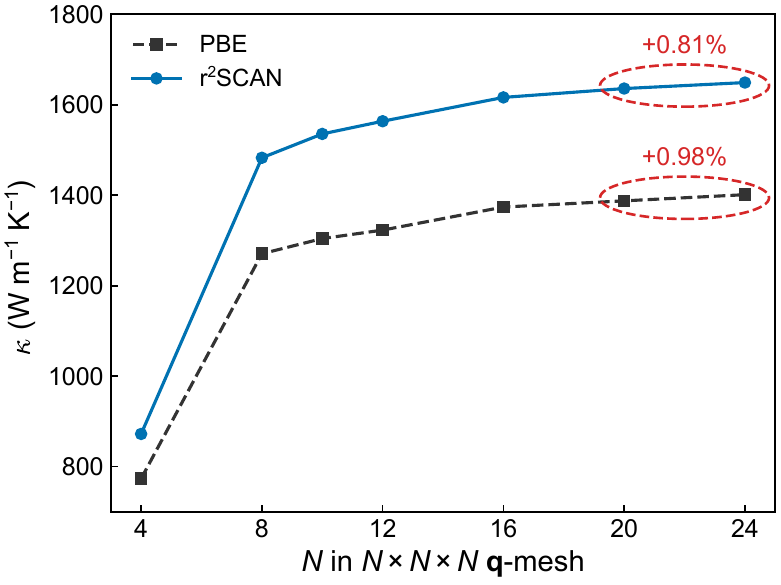}
    \caption{Convergence of the room-temperature thermal conductivity with $\mathbf{q}$-point sampling.
    The changes in thermal conductivity predicted by PBE and $\mathrm{r^{2}SCAN}$ are smaller than 1\% as the $\mathbf{q}$-point mesh approaches $24\times24\times24$.}
    \label{fig:conv-TC-mesh}
\end{figure}

\appadded{Appendix Figure~\ref{fig:conv-TC-mesh} tests whether the difference between the two thermal conductivities at 300 K in Fig.~\ref{fig:TC} is sensitive to q-point sampling in the first Brillouin zone.
Refining the \textbf{q}-mesh from $20^{3}$ to $24^{3}$ raises the thermal conductivity by less than 1\% with both PBE and $\mathrm{r^{2}SCAN}$ $xc$ functionals.
The thermal conductivity from $\mathrm{r^{2}SCAN}$ is higher on every $\mathbf{q}$-mesh tested.
On the finest mesh, the two predictions still differ by 17.7\% relative to PBE, well above the change on the final refinement.}

\appadded{In Appendix Table~\ref{tab:cubic-quatic}, the cubic and quartic force-constant norms exceed their PBE values by 4.71\% and 4.25\% with $\mathrm{r^{2}SCAN}$ and by about 11.08\% and 12.14\% with the local density approximation (LDA).
For 4--8~THz acoustic modes, the mean three- and four-phonon scattering rates both fall from PBE to $\mathrm{r^{2}SCAN}$ (Appendix Table~\ref{t:hybrid}).
Each collision samples a projection of the tensor onto the participating phonon eigenvectors. The frequencies and thermal occupations of those modes also enter the collision weights in Fig.~\ref{fig:PS-WPS}(b,e).}

\begin{table}[ht!]
    \centering
    \caption{Anharmonic force constants calculated with the three $xc$ functionals.
    The table gives the real-space 2-norms of the cubic and quartic force constants calculated with PBE, $\mathrm{r^{2}SCAN}$, and LDA.
    The changes ($\Delta\Phi$) are referred to the PBE values, $\Delta\Phi_f=(\lVert\Phi_f\rVert_{2}/\lVert\Phi_{\mathrm{PBE}}\rVert_{2}-1)\times100\%$.}
\begin{tabular}{p{5cm}p{2cm}p{2cm}p{2cm}p{2cm}p{2cm}}
\hline
\hline
Tensor       & PBE     & $\mathrm{r^{2}SCAN}$ & LDA & $\Delta\Phi_{\mathrm{r^{2}SCAN}}$ & $\Delta\Phi_{\mathrm{LDA}}$  \\ 
\hline 
Cubic ($\mathrm{eV/\AA^{3}}$) & 245.70  & 257.27 & 272.91 & +4.71\% & +11.08\% \\
Quartic ($\mathrm{eV/\AA^{4}}$) & 1397.01 & 1456.43 & 1566.64 & +4.25\%  & +12.14\% \\
\hline
\hline
\end{tabular}
    \label{tab:cubic-quatic}
\end{table}

\appadded{The exchanges in Appendix Table~\ref{t:hybrid} separate the effects of changing the harmonic and the anharmonic force constants (FCs).
With the PBE harmonic FCs held fixed, substituting the larger $\mathrm{r^{2}SCAN}$ cubic and quartic FCs (Appendix Table~\ref{tab:cubic-quatic}) increases both mean acoustic scattering rates and lowers $\kappa$ from 1401 to 1264~$\mathrm{W\,m^{-1}\,K^{-1}}$.
Keeping those same anharmonic FCs and changing the harmonic FCs to $\mathrm{r^{2}SCAN}$ raises $\kappa$ to 1649~$\mathrm{W\,m^{-1}\,K^{-1}}$.
The reciprocal comparison gives a similar response.
With the PBE anharmonic FCs held fixed, the same change of harmonic model raises $\kappa$ from 1401 to 1820~$\mathrm{W\,m^{-1}\,K^{-1}}$ and lowers both scattering rates.}

\begin{table*}[ht!]
\centering
\caption{Phonon scattering rates and thermal conductivities for different combinations of harmonic and anharmonic FCs.
Phonon scattering rates ($\Gamma$) are averaged over acoustic modes between 4 and 8~THz. The harmonic inputs comprised the relaxed crystal structure, second-order force constants, electronic dielectric tensor, and Born effective charges, whereas the anharmonic inputs comprised the cubic and quartic force constants, which were exchanged
together without rescaling.
All quantities are calculated at 300~K.}\label{t:hybrid}
\begin{tabular}{p{2.5cm}p{2.5cm}p{2.5cm}p{2.5cm}p{2.5cm}p{2.5cm}}
\hline
\hline
Harmonic & Cubic & Quartic & $\langle\Gamma^{3}\rangle$ (10$^{-3}$ps$^{-1}$) & $\langle\Gamma^{4}\rangle$ (10$^{-3}$ps$^{-1}$) & $\kappa$ ($\mathrm{W\,m^{-1}\,K^{-1}}$) \\
\hline
$\mathrm{r^{2}SCAN}$ & $\mathrm{r^{2}SCAN}$ & $\mathrm{r^{2}SCAN}$ & 2.08 & 1.11 & 1649 \\
PBE & PBE & PBE & 2.46 & 1.38 & 1401 \\
PBE & $\mathrm{r^{2}SCAN}$ & $\mathrm{r^{2}SCAN}$ & 2.91 & 1.51 & 1264 \\
$\mathrm{r^{2}SCAN}$ & PBE & PBE &  1.76 & 1.01 & 1820 \\
\hline
\hline
\end{tabular}
\end{table*}

\appadded{For the two unmixed cases, the mean three- and four-phonon rates in Table~\ref{t:hybrid} decrease from 2.46 to 2.08~ns$^{-1}$ and from 1.38 to 1.11~ns$^{-1}$, respectively.
These changes agree with the 15.3\% and 19.4\% decreases in Fig.~\ref{fig:PS-WPS}(c,f) for acoustic modes between 4 and 8~THz.
Over the same interval, the unweighted phase spaces decrease by only 3.4\% and 2.7\%, while the corresponding weighted phase spaces decrease by 20.6\% and 23.4\%.}

\appadded{Appendix Table~\ref{tab:mass-hardening} tests how much the conductivity can change even when two harmonic spectra coincide.
Reducing only the boron mass by 5\% raises $\kappa$ by 45~$\mathrm{W\,m^{-1}\,K^{-1}}$ relative to the $\mathrm{r^{2}SCAN}$ reference.
Reducing both masses by 5\% or multiplying the harmonic force constants by $1/0.95$ at fixed mass scales the dynamical matrix by the same factor, $1/0.95$.
Both perturbations therefore raise every phonon frequency by 2.60\% and yield identical group velocities and weighted phase spaces at 300~K.
Yet their thermal conductivities are 1709 and 1980~$\mathrm{W\,m^{-1}\,K^{-1}}$, respectively.
The lighter masses also increase the mass-normalized anharmonic phonon couplings, offsetting part of the thermal conductivity gain from hardening.}

\begin{table*}[ht!]
\centering
\caption{Phonon hardening through changes in atomic mass or harmonic stiffness.
The table gives the thermal conductivity of c-BAs at 300~K for each perturbation. Changes are relative to the unperturbed $\mathrm{r^{2}SCAN}$ c-BAs.
The last two cases have identical harmonic spectra.}
\label{tab:mass-hardening}
\begin{tabular}{p{8cm}p{3.5cm}p{3.5cm}}
\hline
\hline
Perturbation                            & $\kappa$ ($\mathrm{W\,m^{-1}\,K^{-1}}$) & Change (\%) \\
\hline
Reference                               & 1649  & 0.00        \\
B mass reduced by 5\%                   & 1694  & +2.72       \\
Both masses reduced by 5\%              & 1709  & +3.66       \\
Harmonic stiffness multiplied by 1/0.95 & 1980  & +20.09      \\
\hline
\hline
\end{tabular}
\end{table*}

\clearpage

\subsection*{Appendix II: Discussion on LDA $xc$ functional}\label{secA2}

\begin{figure}[ht!]
    \centering
    \includegraphics[width=16cm]{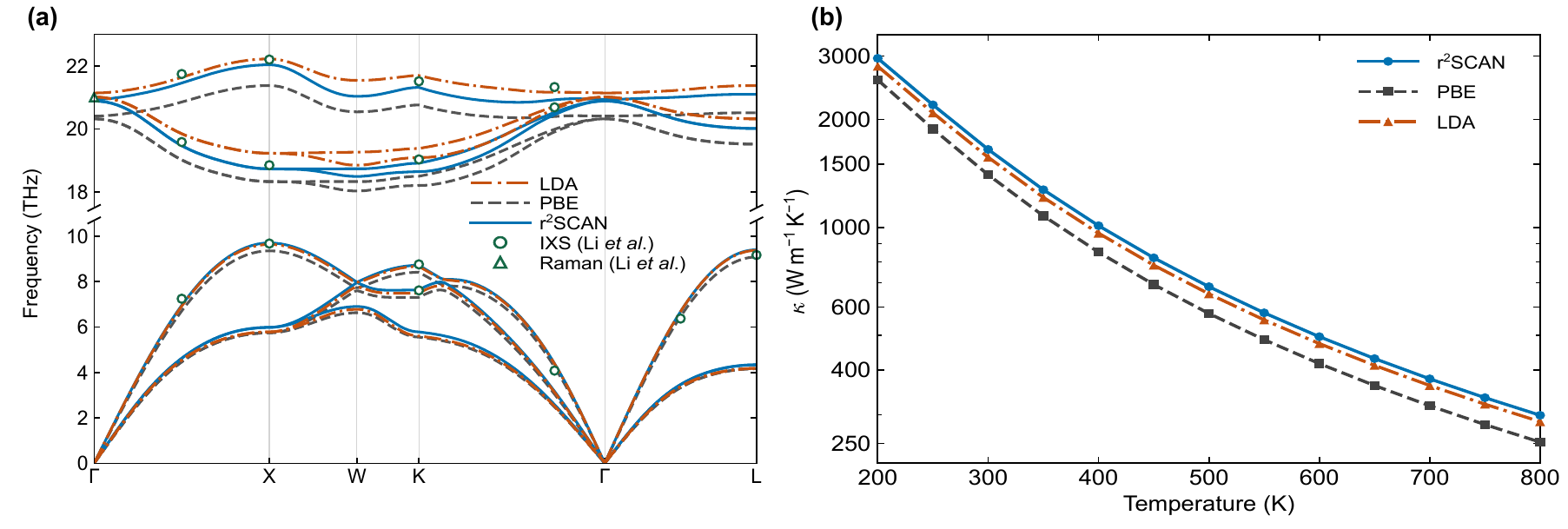}
    \caption{(a) The harmonic spectra of c-BAs from different $xc$ functionals. The harmonic forces were calculated using DFPT, with lattice geometries optimized using the corresponding $xc$ functionals. (b) The thermal conductivity from different $xc$ functionals. The iterative solution of the phonon BTE is calculated at the \textbf{q}-mesh of $24\times24\times24$.}
    \label{fig:LDA-PBE-r2SCAN-dispersion}
\end{figure}

\appadded{Appendix Figure~\ref{fig:LDA-PBE-r2SCAN-dispersion}(a) adds the local density approximation (LDA) to the spectral comparison in Fig.~\ref{fig:disp}. For the LDA calculations, we employed scalar-relativistic ONCV pseudopotentials from the Dojo library.
The As $3d^{10}$ semicore electrons were explicitly treated as valence electrons.
Despite its more restrictive treatment of exchange and correlation compared with PBE and $\mathrm{r^{2}SCAN}$, LDA and $\mathrm{r^{2}SCAN}$ acoustic branches nearly coincide along much of the plotted path.
At the $X$ point, LDA closely reproduces the upper optical frequency near 22.2~THz.
For the lower optical branch at $X$, LDA lies above the measurement and PBE below it.
Here $\mathrm{r^{2}SCAN}$ gives the closest frequency~\cite{li2022anomalous}.}

\appadded{Across 200--800~K, the LDA thermal conductivity lies between the PBE and $\mathrm{r^{2}SCAN}$ curves in Appendix Figure~\ref{fig:LDA-PBE-r2SCAN-dispersion}(b). It is $\sim 1568$~$\mathrm{W\,m^{-1}\,K^{-1}}$ at 300~K.
LDA gives the largest cubic and quartic norms, about 11\% and 12\% above PBE, respectively (Appendix Table~\ref{tab:cubic-quatic}).
The norms and thermal conductivities thus rank the three functionals differently. 
The origin of this apparent discrepancy becomes clearer when the harmonic spectrum is taken into account. Relative to PBE, LDA predicts higher phonon frequencies across much of the Brillouin zone. For acoustic phonons between 4 and 8~THz, the unweighted three-phonon phase space even increases by 7\%. Yet the weighted phase spaces for both three- and four-phonon processes decrease by approximately 17\%, accompanied by a reduction of approximately 15\% in both scattering rates. These results provide further evidence that the harmonic spectrum can substantially weaken anharmonic scattering, even in the presence of larger anharmonic force constants. The comparison with $\mathrm{r^{2}SCAN}$ is also instructive. Although LDA predicts slightly higher optical phonon frequencies along several high-symmetry directions, its acoustic branches are generally softer. The resulting balance yields larger weighted phase spaces for both three- and four-phonon processes and a lower thermal conductivity. This comparison highlights the importance of an accurate description of the entire phonon spectrum, as the frequencies of all participating modes enter the statistical and inverse-frequency weights of individual scattering processes.
}

\begin{figure}[ht!]
    \centering
    \includegraphics[width=16cm]{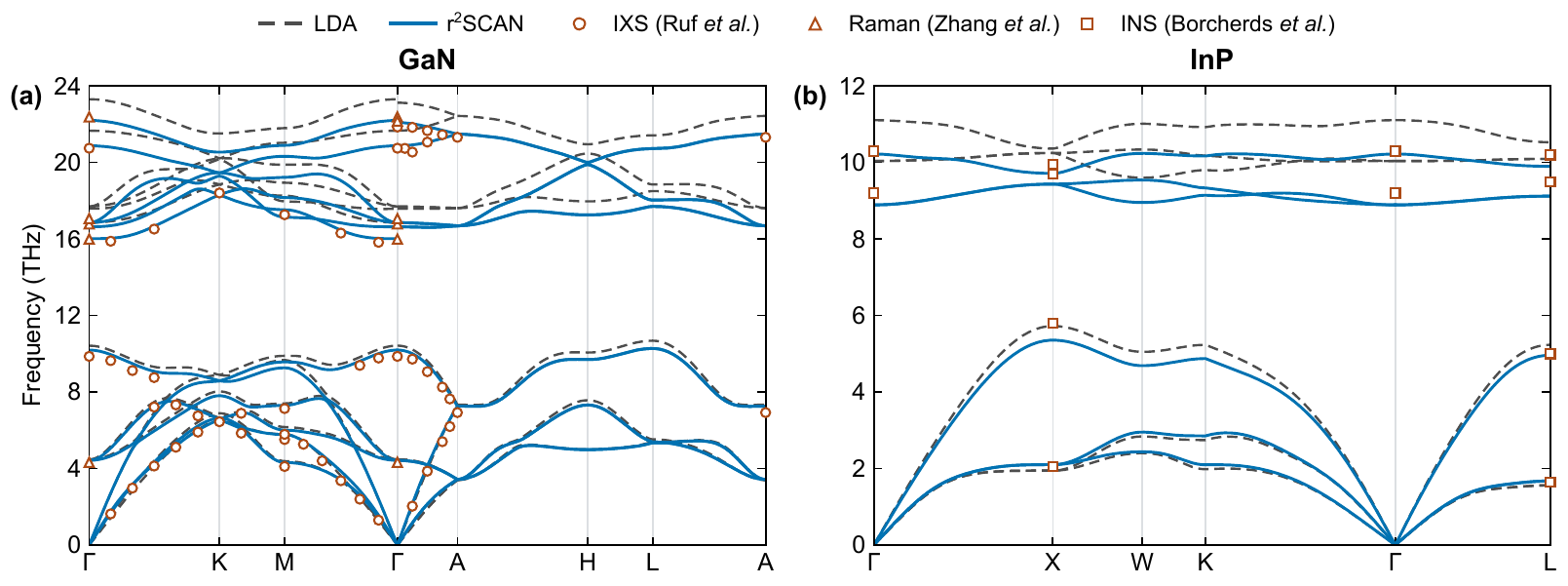}
    \caption{The harmonic spectra of (a) wurtzite GaN and (b) zinc-blende InP calculated with different $xc$ functionals.
    Experimental phonon frequencies for wurtzite GaN were obtained from IXS~\cite{ruf2001phonon} and Raman spectroscopy \cite{zhang1997raman}, and those for zinc-blende InP from inelastic neutron scattering (INS)~\cite{borcherds1975phonon}.}
    \label{fig:GaN-InP-LDA-r2SCAN}
\end{figure}

\appadded{
Historically, the LDA has been widely used in first-principles calculations of lattice dynamics and thermal transport owing to its computational efficiency and the limited availability of more advanced $xc$ functionals.
However, its tendency to overbind atoms can lead to an underestimation of equilibrium lattice constants and, consequently, an overestimation of optical phonon frequencies.
To examine whether these discrepancies can be reduced without empirical adjustments to the crystal structure, we compare the phonon dispersions obtained with LDA and $\mathrm{r^{2}SCAN}$ at their respective equilibrium geometries.
In wurtzite GaN, $\mathrm{r^{2}SCAN}$ places the highest zone-centre optical mode near the Raman peak at 22~THz, which LDA significantly overestimates (Appendix Figure~\ref{fig:GaN-InP-LDA-r2SCAN}(a)).
In zinc-blende InP, $\mathrm{r^{2}SCAN}$ more closely reproduces both zone-centre optical frequencies, although LDA gives a more accurate longitudinal acoustic frequency at the $X$ point (Appendix Figure~\ref{fig:GaN-InP-LDA-r2SCAN}(b)). 
These comparisons illustrate how the choice of $xc$ functional can affect the predictive accuracy of harmonic phonon spectra beyond c-BAs. 
The harmonic control of anharmonic scattering identified here may therefore extend to a much broader class of semiconductors, calling for a reassessment of established thermal conductivity benchmarks. 
In particular, materials whose harmonic phonon frequencies have been systematically underestimated may possess substantially higher intrinsic thermal conductivities than previously anticipated. 
By eliminating the need for empirical adjustments to reproduce measured phonon spectra, our fully first-principles approach offers a route to identifying such materials and guiding future experimental exploration.}

\end{document}